\documentclass[11pt,a4paper]{article}
\pdfoutput=1
\usepackage{jcappub}
\usepackage[utf8]{inputenc}
\usepackage{amsmath,amssymb,mathrsfs}
\usepackage{booktabs}
\usepackage{graphicx}
\usepackage{xcolor}
\usepackage{tikz}
\usepackage{microtype}

\newcommand{\CLASS}{\textsc{class}}
\newcommand{\CLASSpp}{\textsc{class}\texttt{++}}
\newcommand{\CLiENT}{\textsc{client}}
\newcommand{\CAMB}{\textsc{camb}}
\newcommand{\nuH}{\nu_H}
\newcommand{\nul}{\nu_\ell}
\newcommand{\dd}{{\rm d}}
\newcommand{\aPi}{a^4\Pi}
\newcommand{\kms}{\mathrm{km\,s^{-1}\,Mpc^{-1}}}
\newcommand{\dsP}{Planck+BAO+SN}
\newcommand{\dsS}{SPA+BAO+SN}

\title{Neutrino decay in cosmology: full solution and constraints}

\author[a]{Steen Hannestad}
\author[a]{and Thomas Tram}
\affiliation[a]{Department of Physics and Astronomy, Aarhus University, DK-8000 Aarhus C, Denmark}
\emailAdd{sth@phys.au.dk}
\emailAdd{thomas.tram@phys.au.dk}

\abstract{We study the decay of a massive active neutrino into a massless active neutrino and a massless scalar,
$\nuH \leftrightarrow \nul + \varphi$, including the inverse decay and the full quantum statistics of all three
particles. We solve the momentum-dependent Boltzmann equations at the background and the linear perturbation level
in the Einstein--Boltzmann solver \CLASSpp{}, and use the solution to build two cheaper descriptions: one with a few
momentum moments of the daughters, and a relaxation-time approximation calibrated on the measured isotropisation
rate. Both reproduce the CMB spectra of the full solution to about 0.1\%. The measured rate has terms of order
$\gamma^{-3}$ and $\gamma^{-5}$ in the Lorentz factor of the parent. The first is important far from detailed
balance, and the second dominates close to it, at the decay rates that affect the CMB. We then confront the model
with data, and in order to compute posteriors and profile likelihoods we have used the likelihood emulator
\CLiENT{}. With Planck, DESI and Pantheon+ we find $\tau_0 > 3.8\times10^6$\,s at 95\% for the rest-frame lifetime
of a 0.05\,eV neutrino, with a prior flat in the decay rate. This corresponds to $g < 2.1\times10^{-10}$ for the Yukawa
coupling of Majorana neutrinos to the scalar. With ACT and SPT replacing Planck on small scales, the
best fit moves to a lifetime of about $5\times10^6$\,s, where the decay and inverse decay isotropise the neutrinos
before recombination. The fit improves by $\Delta\chi^2 = -5.8$ compared with a stable neutrino, but only by $-2.3$
compared with the best fit at small decay rates, where the decay merely removes the mass of the neutrino. This
preference is due to ACT and to Planck at $\ell<1000$, while SPT disfavours it.}


\begin{document}
\maketitle
\flushbottom

%==========================================================================================================
\section{Introduction}
\label{sec:intro}

Cosmology has a long and established history as a laboratory for neutrino physics, beginning with energy density
constraints on the neutrino mass in the 1960s~\cite{Gershtein:1966gg,Cowsik:1972gh} and evolving to modern structure
formation constraints on the neutrino mass, the effective number of neutrino species and possible interactions beyond
the weak interaction of the Standard Model. Neutrinos are the only particles of the Standard Model whose absolute mass
is still unknown. Oscillation experiments measure the two mass splittings~\cite{Esteban:2024eli}, and the tightest
upper bounds on the masses themselves come from cosmology~\cite{Planck:2018vyg,DESI:2025zgx,Elbers:2025vlz}. These
bounds assume that the neutrinos are stable and free-streaming from their decoupling at $T\sim1$\,MeV until today. If
neutrinos decay on cosmological time scales the assumption fails, and the mass bound can be relaxed
considerably~\cite{Chacko:2019nej,Escudero:2020ped,FrancoAbellan:2021hdb}. This has become more interesting since the
combination of CMB and DESI data now prefers less neutrino mass than the minimum allowed by
oscillations~\cite{Craig:2024tky,Green:2024xbb,Elbers:2025vlz}.

Studies of neutrino decays, typically into a lighter mass state and a new scalar or pseudo-scalar, initially
focused mainly on energy density considerations for very late and non-relativistic decays. In this case the kinematics
of the decay simplifies drastically, and inverse decays are never important. However, starting with the early work of
ref.~\cite{Kawasaki:1992kg}, the effect of relativistic decays on cosmological observables was also investigated. Early
works mainly used constraints on the total energy density, e.g.\ of the decay products, and from nucleosynthesis, but
with the advent of precision measurements of the CMB and the large-scale structure it became apparent that these
observables are potentially much more powerful for constraining the properties of decaying neutrinos with masses
below the MeV range.

The simplest example is the decay of an active neutrino into a massless active neutrino and a massless scalar,
\begin{equation}
  \nuH \;\longleftrightarrow\; \nul + \varphi ,
  \label{eq:process}
\end{equation}
which appears naturally if lepton number is a spontaneously broken global symmetry and $\varphi$ is the associated
Goldstone boson, the majoron~\cite{Chikashige:1980ui,Gelmini:1980re,Schechter:1981cv,Escudero:2019gvw}. If a mother
particle is allowed to decay into daughter particles, the inverse decay is also possible: the daughters can combine
and reform the mother. This is only allowed if the daughters carry enough energy compared with the rest mass of the
mother, but in the early Universe this condition is easily fulfilled. Cosmological data is sensitive to the process
in two ways. The first one is the mass: when the heavy neutrino decays into massless particles, its contribution to
the matter density disappears. With the inverse decay included, the parent only disappears when it becomes
non-relativistic, so for fast decays this epoch is set by its mass and not by the decay rate. The second one is more
subtle: decays and inverse decays redistribute the momenta of the
neutrinos, and if this happens fast enough compared with the expansion rate, the neutrinos lose their anisotropic stress
and stop free-streaming. This changes the phase and amplitude of the acoustic peaks~\cite{Bashinsky:2003tk,
Follin:2015hya,Baumann:2015rya}.

It was realised in early works that non-standard neutrino interactions can lead to a suppression of the anisotropic
stress in the neutrino sector, which in turn leads to an enhancement of the CMB fluctuations on some
scales~\cite{Hannestad:2004qu,Bell:2005dr}, and such interactions have been studied in detail
since~\cite{Basboll:2008fx,Cyr-Racine:2013jua,Archidiacono:2013dua,Oldengott:2014qra,Oldengott:2017fhy,
Kreisch:2019yzn}. In ref.~\cite{Hannestad:2005ex} this argument was extended to neutrino decays, in which
the combination of fast decays and inverse decays can erase the anisotropic stress at a rate $\Gamma_T$, which we call
the isotropisation rate. It was noted, however, that neutrino decays are very inefficient at erasing anisotropic
stress, because relativistic decay products are almost collinear with the momentum of the parent particle: in the rest
frame of the parent the decay is isotropic, but a parent with Lorentz factor $\gamma$ emits its daughters into a cone
of opening angle $1/\gamma$. This leads to a simple estimate of the effective momentum transport rate in the medium,
$\Gamma_T \sim \Gamma\gamma^{-3}$, where $\Gamma = 1/\tau_0$ is the rest-frame decay rate of the parent.

However, it was subsequently noted that, although $\Gamma\gamma^{-3}$ is indeed an accurate estimate of the rate at
which the momenta are randomised, it is not an accurate measure of the rate at which anisotropic stress is erased.
Based on a linearisation framework in the limit $\gamma\to\infty$, it was found in ref.~\cite{Barenboim:2020vrr} that
the contribution of order $\gamma^{-3}$ cancels at detailed balance, and that the actual rate with which anisotropic stress is
suppressed is roughly $\Gamma_T\sim\Gamma\gamma^{-5}$, significantly slower than found in
ref.~\cite{Hannestad:2005ex}. The difference is not academic, since a bound on $\Gamma_T$ translates into a bound on
the lifetime which scales as $m_{\nuH}^3$ or $m_{\nuH}^5$. Chen et al.\ later used the $\gamma^{-5}$ rate, together
with the phase-space suppression of the decay for a massive daughter, to derive the bounds that are currently
used~\cite{Chen:2022idm}.

One obvious weakness of all of the above treatments is that they rely on a variety of simplifications rather than an
actual \textit{ab initio} solution of the Boltzmann equations, and the full equations with the inverse decay have
never been solved for the perturbations. There are several reasons why this is the case. First, the decay introduces
a new time scale, given by the decay rate in the cosmic frame, $\Gamma_* \sim \Gamma\,m_{\nuH}/T$. This time scale can
become very short compared with the expansion time scale $H^{-1}$, and the equations become stiff. Furthermore, since
the decay has a boson in the final state, the stimulated emission factor $1+f_\varphi$ can become extremely large at
small momenta~\cite{Kaiser:1993bt,Starkman:1993ik,Hannestad:1997ai}, and close to detailed balance the collision term
is a small difference of large terms. Numerical convergence then requires resolving the distribution functions on a
fine grid in momentum space, and since small errors in the collision term accumulate over a number of decays and
inverse decays proportional to $\Gamma$, the discretisation must become more accurate as $\Gamma$ grows. This means
that to properly follow the decay in
an Einstein--Boltzmann solver such as \CLASS{}~\cite{Lesgourgues:2011re,Blas:2011rf} or \CAMB{}~\cite{Lewis:1999bs},
it is necessary to use a progressively smaller time step \textit{and} a fine momentum grid. Finally, on such grids
the collision integrals must still conserve number, energy and momentum to high precision over the whole history of
the Universe.

In this paper we demonstrate a convergent \textit{ab initio} numerical solution of both the background and the
perturbations, up to decay rates where one spectrum costs about $10^4$ core-hours, and it is the basis of the cheaper
description with which we constrain the decay. The first part of the paper presents the full
solution of the momentum-dependent Boltzmann equations of all three species, with quantum statistics, implemented in
the Einstein--Boltzmann solver \CLASSpp{}, a C\texttt{++} version of \CLASS{}. We use it to build a ladder of cheaper
descriptions: first one in which the daughters are described by a few momentum moments, and then a controlled
scheme based on the relaxation-time approximation of the daughters, which we call the proxy. We measure the
isotropisation rate from the full solution and find that it has both a $\gamma^{-3}$ and a $\gamma^{-5}$ term. The
first is important far from detailed balance, and the second dominates close to it, at the decay rates that affect
the CMB, with about half the normalisation derived in ref.~\cite{Barenboim:2020vrr}. The proxy uses the measured
rate, and it is what makes parameter inference possible. In the second part we confront it with two combinations of
current data, using the likelihood emulator \CLiENT{}~\cite{Janken:2025wlq}. With Planck on all scales we find a
bound on the decay rate. With ACT and SPT replacing Planck on small scales, the best fit moves to a decay rate where
the neutrinos are isotropised before recombination. This preference is mild, and it is due to ACT and to Planck at
$\ell<1000$, while SPT disfavours it. At small decay rates both combinations of data improve slightly, since the decay
converts the mass of the neutrino into radiation, and this is the same preference for less neutrino mass as in
refs.~\cite{Craig:2024tky,Green:2024xbb,Elbers:2025vlz}.

The paper is organised as follows. In section~\ref{sec:model} we present the model, and in section~\ref{sec:numerics}
the numerical implementation. Section~\ref{sec:ladder} contains the results of the full solution and its
approximations, and section~\ref{sec:data} the constraints from data. We conclude in section~\ref{sec:conclusions}.
The appendices describe the discretisation of the collision term and the exponential integrator.

%==========================================================================================================
\section{The model}
\label{sec:model}

We consider the Yukawa coupling $g$ of ref.~\cite{Barenboim:2020vrr} between a heavy active neutrino $\nuH$, a
light active neutrino $\nul$ and a scalar $\varphi$, and take both daughters to be massless. For Majorana neutrinos the rest-frame
decay rate is then $\Gamma = g^2 m_{\nuH}/(4\pi)$ (the Dirac case is smaller by a factor of four, which only rescales
the coupling at fixed $\Gamma$). The model is therefore described by two parameters,
the mass $m_{\nuH}$ of the parent and its rest-frame decay rate $\Gamma = 1/\tau_0$, which we quote in units of
$\kms$ ($1\,\kms = 3.24\times10^{-20}\,\mathrm{s^{-1}}$). We follow the notation of
ref.~\cite{Barenboim:2020vrr}, where the full derivation of the equations below can be found.

\subsection{Background}

Since the daughters are massless, a parent with comoving momentum $q_1$ and energy $\epsilon_1 = (q_1^2 +
a^2m_{\nuH}^2)^{1/2}$ emits the neutrino with a momentum in the band
\begin{equation}
  q_2 \in \left[\tfrac{1}{2}(\epsilon_1 - q_1),\;\tfrac{1}{2}(\epsilon_1 + q_1)\right],
  \qquad q_3 = \epsilon_1 - q_2 ,
  \label{eq:band}
\end{equation}
and the three equations for the background phase-space densities $\bar f_i$ are integrals over this band of one
combination of the occupations,
\begin{equation}
  \Lambda(q_1,q_2,q_3) = \bar f_{\nul}(q_2)\,\bar f_\varphi(q_3) - \bar f_{\nuH}(q_1)
   + \bar f_{\nuH}(q_1)\bigl[\bar f_{\nul}(q_2) - \bar f_\varphi(q_3)\bigr] .
  \label{eq:Lambda}
\end{equation}
The first term is the inverse decay, the second the decay, and the last one comes from Pauli blocking and stimulated
emission. With $K \equiv a^2 m_{\nuH}\Gamma$ the equations are
\begin{equation}
  \frac{\partial \bar f_{\nuH}}{\partial\tau} = \frac{K}{\epsilon_1 q_1}\int_{q_{2-}}^{q_{2+}}\!\dd q_2\,\Lambda,
  \qquad
  \frac{\partial \bar f_{\nul}}{\partial\tau} = -\frac{K}{q_2^{2}}\int\!\dd q_1\,\frac{q_1}{\epsilon_1}\,\Lambda,
  \qquad
  \frac{\partial \bar f_{\varphi}}{\partial\tau} = -\frac{2K}{q_3^{2}}\int\!\dd q_1\,\frac{q_1}{\epsilon_1}\,\Lambda ,
  \label{eq:bg}
\end{equation}
where $\tau$ is conformal time and the factor 2 is the ratio of the internal degrees of freedom of the neutrinos
(two) and the scalar (one). $\Lambda$ vanishes when
all three species have equilibrium distributions at a common temperature with $\mu_{\nuH} = \mu_{\nul} +
\mu_\varphi$. This is detailed balance. Note that $\Lambda$ is a small difference of large terms close to detailed
balance, and this property is what makes the problem numerically hard.

\subsection{Perturbations}

We expand the perturbations of the phase-space densities in Legendre multipoles as usual~\cite{Ma:1995ey}, and use
the perturbation $F_i \equiv \delta f_i$ itself as variable instead of the relative perturbation $\delta f_i/\bar f_i$.
The free-streaming part of the Boltzmann hierarchy is standard, and the collision term is the linearisation of
equation~\eqref{eq:Lambda},
\begin{equation}
  \left.\frac{\partial}{\partial\tau}
  \begin{pmatrix} F_{\nuH,\ell} \\ F_{\nul,\ell} \\ F_{\varphi,\ell} \end{pmatrix}\right|_{\rm coll}
  = M_\ell(a)
  \begin{pmatrix} F_{\nuH,\ell} \\ F_{\nul,\ell} \\ F_{\varphi,\ell} \end{pmatrix} ,
  \label{eq:Ml}
\end{equation}
where the operator $M_\ell$ acts on the momentum dependence and is given in section 4.3 of
ref.~\cite{Barenboim:2020vrr}. It depends on the background but not on the wavenumber $k$. The angular dependence
enters through Legendre polynomials of the angles between the momenta of the three particles, which are fixed by the
kinematics. Using $F_i$ as variable means that no $1/\bar f_i$ appears in the collision term, which is important for a
daughter that starts out empty.

\subsection{The isotropisation rate}
\label{sec:model:rate}

What the CMB sees is the anisotropic stress of the sector, i.e.\ the momentum-weighted $\ell=2$ moments of the three
species. We follow ref.~\cite{Barenboim:2020vrr} and define the combination $\aPi$, in which the factor $a^4$ removes
the redshift of a relativistic species. For a free-streaming sector $\aPi$ oscillates with constant amplitude. If
the collision term can be written in relaxation form,
\begin{equation}
  \left(\frac{\dd\,\aPi}{\dd\tau}\right)_{\!C} \simeq -\,a\,\Gamma_T\, \aPi ,
  \label{eq:relax}
\end{equation}
then $\Gamma_T$ is the isotropisation rate, and the sector stops free-streaming when $\Gamma_T$ exceeds the Hubble
rate. Expanding the collision term in the small parameter $a^2m_{\nuH}^2/q_1^2$ gives two terms. The leading one is of
order $\gamma^{-3}$, and it cancels between the parent and the daughters at detailed balance. Away from detailed
balance it does not cancel, and in section~\ref{sec:ladder:rate} we find that it switches off as the square root of
the departure from detailed balance. The next-to-leading term is of order $\gamma^{-5}$ and
survives~\cite{Barenboim:2020vrr}. However, this expansion is valid for a single momentum, and the rate involves the
integral over the whole distribution of the parent. In the Maxwell--Boltzmann approximation, and assuming the same
relative perturbation in all three species~\cite{Barenboim:2020vrr,Chen:2022idm}, the two terms become proportional
to $X^3\Phi_2(X)$ and $X^5\Phi_4(X)$, with $X \equiv a m_{\nuH}/T_0$ where $T_0$ is the comoving temperature of the
parent, and
\begin{equation}
  \Phi_n(X) \equiv \int_0^\infty\!\dd u\;\frac{u^3\,e^{-\sqrt{u^2+X^2}}}{(u^2+X^2)^{n/2}} ,
  \label{eq:Phi}
\end{equation}
which can be done analytically,
\begin{equation}
  \Phi_2(X) = (1+X)e^{-X} - X^2\,\Gamma(0,X),
  \qquad
  \Phi_4(X) = \tfrac12 e^{-X}(X-1) + \Bigl(1-\tfrac{X^2}{2}\Bigr)\Gamma(0,X),
  \label{eq:Phiclosed}
\end{equation}
where $\Gamma(0,X)$ is the incomplete gamma function. $\Phi_4$ is the function $\mathscr{F}$ of
ref.~\cite{Chen:2022idm}. For $X\to0$ we have $\Phi_2\to1$ and $\Phi_4\to\ln(1/X)$, so the two terms reduce to the
familiar $\gamma^{-3}$ and $\gamma^{-5}$ (up to a logarithm), while both vanish exponentially when the parent becomes
non-relativistic and the inverse decay is kinematically forbidden. We return to the rate in
section~\ref{sec:ladder:rate}.

%==========================================================================================================
\section{Numerical implementation}
\label{sec:numerics}

The implementation is a set of species in \CLASSpp{}, which share the momentum grids~\cite{Lesgourgues:2011rh} and the treatment of
decay products with the decaying warm dark matter of ref.~\cite{Holm:2022eqq}. This section summarises what is new: the
discretisation of the collision term, the time integration, the three levels of description of the daughters and
the measurement of the isotropisation rate. The details of the first two are given in appendices~\ref{app:collision} and~\ref{app:etd}.

\subsection{Discretising the collision term}

Each species is described on a grid in comoving momentum. The continuum equations~\eqref{eq:bg} conserve energy and
the numbers of $\nuH+\nul$ and of $\nuH+\varphi$, and their linearisation conserves momentum, but the proof of this
relies on reordering a double integral under the kinematic constraint $\epsilon_1 = q_2+q_3$. If the three integrals are discretised independently, conservation is lost, and the error
accumulates over the $10^4$ steps of a cosmological run. Previous implementations restored the conservation laws by
rescaling the derivatives of the daughters at each step (section 6.4.1 of ref.~\cite{Holm:2024thesis}). We instead
discretise the transitions themselves. For each parent bin we
place nodes across the band~\eqref{eq:band}, gather the daughter occupations at the nodes, evaluate
$\Lambda$ once per node, and scatter the result back into the derivatives of all three species with the same
weights. Since the partner momentum $q_3 = \epsilon_1-q_2$ is exact at each node, number and energy are conserved to
machine precision at any resolution. The daughter occupations are gathered by interpolating the logarithm of
$(1\mp\bar f)/\bar f$ linearly in $q$, with the upper sign for the neutrino and the lower one for the
scalar.\footnote{The full solution and the six moments of section~\ref{sec:ladder} were computed before we adopted
this gather, with $\bar f$ itself interpolated linearly. Detailed balance then only holds to second order in the
daughter momentum spacing, and the occupations must be kept positive by a correction that misplaces energy by an
amount of the order of the grid spacing. Since these errors are amplified by $\Gamma$, the daughter grids of these
runs grow with $\Gamma$.} We use this quantity because it is linear in $q$ when the daughters are in
equilibrium: for a massless particle with a Fermi--Dirac or Bose--Einstein distribution of temperature $T$ and
chemical potential $\mu$, it is equal to $(q-\mu)/T$. The interpolation is thus exact at equilibrium. In
appendix~\ref{app:collision} we show that, together with the exact kinematics at each node, this makes the discrete
collision term vanish exactly at detailed balance, just as the continuum one does. The gathered occupation also vanishes when either of the two
neighbouring bins is empty, so an empty daughter bin is never charged for particles that its neighbour holds, and it
cannot be driven negative (appendix~\ref{app:collision}). The perturbation operator $M_\ell$ is built from the same
transitions, with the Legendre polynomials evaluated at the exact kinematics of each node.

\subsection{Time integration}

When $\Gamma$ is large, the collision term makes the equations stiff: the parent decays and is regenerated many
times per Hubble time, and an explicit integrator must resolve this. The stiffness sits almost entirely in the
diagonal of the Jacobian, the loss rate of each momentum bin. For this reason we use an exponential integrator of fourth
order, which treats the diagonal exactly and the rest explicitly~\cite{CoxMatthews:2002,Hochbruck:2010}. At $\Gamma =
10^9\,\kms$ it is five times faster than an explicit integrator on the perturbations, and at $10^8\,\kms$ more
than an order of magnitude faster on the background (appendix~\ref{app:etd}).

\subsection{Three levels of description}
\label{sec:numerics:tiers}

The parent is cheap and the daughters are not. With 16 momentum bins for the parent and from about 50 to 600 for
each daughter, the daughters carry almost all of the perturbation variables, and in the full solution their number
grows with $\Gamma$. We
have implemented three levels of description, selected by an input parameter:
\begin{enumerate}
\item \emph{The full solution.} Each daughter carries a Boltzmann hierarchy for each momentum bin, and the
  collision operator is applied to all momenta at each wavenumber. Nothing is approximated beyond the momentum grid.
\item \emph{Moments.} The perturbations of each daughter are described by a few momentum moments, and the collision
  operator acting on them is the projection of the operator of the full solution. Since the daughters are massless,
  free-streaming does not mix the moments, so the only approximation is in the collision term. The projection is
  built such that conservation and detailed balance are inherited from the full operator. It only depends on the
  background, so it is tabulated once as a function of $\ln a$ and shared by all wavenumbers. The table starts when the
  collision rate first exceeds $10^{-4}$ of the expansion rate, and it is interpolated linearly between its entries.
  Since the operator varies faster as $\Gamma$ grows, the spacing of the table must decrease with $\Gamma$, and we
  choose it such that the interpolation error of $C_2^{TT}$ is about 0.1\%. We use six moments.
\item \emph{The proxy.} The background is still solved with the full collision term, on a coarser grid, while each
  daughter is described by one momentum-integrated hierarchy, as massless neutrinos usually are. At $\ell\le1$
  the collision term moves energy and momentum between the three species in a way that conserves both exactly. At
  $\ell\ge2$ each multipole is damped at the isotropisation rate,
  \begin{equation}
    \frac{\Gamma_{T,\ell}}{\Gamma} = \frac{\bar\rho_{\nuH}}{\bar\rho_{\rm sec}}\,\frac{1}{12}
    \Bigl[\beta_\ell\, A_3\, \varepsilon^{1/2}\, X^3\Phi_2(X) + \alpha_\ell(X)\, A_5\, X^5\Phi_4(X)\Bigr] ,
    \label{eq:proxyrate}
  \end{equation}
  where $\bar\rho_{\nuH}/\bar\rho_{\rm sec}$ is the energy fraction of the parent in the sector, $\varepsilon$ is the
  departure from detailed balance of the background, defined as the ratio of the net to the gross decay rate of the
  parent, and $\beta_\ell$ and $\alpha_\ell(X)$ are the multipole dependences of the two terms, normalised to unity at
  $\ell=2$ (appendix~\ref{app:collision}). The amplitudes $A_3$ and $A_5$ are calibrated on the rate measured from
  the full solution (section~\ref{sec:ladder:rate}).
\end{enumerate}
The moments are a check of the proxy that is cheap enough to reach decay rates where the full solution is too
expensive. The proxy is what makes parameter inference possible: with the settings of section~\ref{sec:data} an
evaluation of the likelihood takes a few minutes on one core at all $\Gamma$, while the full solution takes thousands
of core-hours at large $\Gamma$ (section~\ref{sec:ladder:ladder}).

\subsection{Measuring the isotropisation rate}
\label{sec:numerics:rate}

We measure $\Gamma_T$ directly from the collision term. Since the anisotropic stress is linear
in the perturbations, we can apply the collision operator to the perturbation vector and contract the result in the
same way, which gives the left-hand side of equation~\eqref{eq:relax} without any differencing. $\aPi$ crosses zero
about a thousand times during the evolution of a mode, so a pointwise ratio is useless. Instead we fit
equation~\eqref{eq:relax} by least squares in bins $b$ of the mean Lorentz factor of the parent,
\begin{equation}
  \Gamma_T^{(b)} = -\frac{\sum_{b}\dd\tau\, a\,\aPi\,\bigl(\dd\,\aPi/\dd\tau\bigr)_C}{\sum_{b}\dd\tau\, a^2\,(\aPi)^2} ,
  \label{eq:estimator}
\end{equation}
which weights each time by the amplitude of the signal. The fit describes the collision term well, with a median
$R^2$ of 0.95, so the relaxation form~\eqref{eq:relax} is a good description of the collision term. We only use bins
where the measured rate is converged in the momentum resolution, which restricts the measurement to $2\lesssim
\gamma\lesssim15$. The measurement needs many values of $\Gamma$, and we make it with the six-moment description of
section~\ref{sec:numerics:tiers} and 64 parent bins, which reproduces the rate of the full solution to better than 1\%
where both have been computed. Each solution gives the rate at seven wavenumbers between $10^{-3}$ and
$0.1\,\mathrm{Mpc^{-1}}$, and at fixed $\gamma$ these agree within the scatter of the fit in
section~\ref{sec:ladder:rate}, so the rate does not depend on $k$.

%==========================================================================================================
\section{Results I: the full solution and its approximations}
\label{sec:ladder}

The main result of this section is that the full solution can be reduced in two steps, to moments and then to the
proxy, without losing accuracy in the CMB spectra. On the way we measure the isotropisation rate, which decides how
the proxy damps the anisotropic stress.

All the computations in this section use a fixed $\Lambda$CDM cosmology and one decaying neutrino with $m_{\nuH} =
0.3$ or 0.06\,eV, starting from a thermal $\nul$ and an empty $\varphi$. The
heavier mass is not allowed by current data, but it makes the effect of the isotropisation large, so it is the more
demanding test. The lighter mass is close to the one we use in section~\ref{sec:data}.

\subsection{The background}
\label{sec:ladder:bg}

\begin{figure}[t]
\centering
\includegraphics[width=\textwidth]{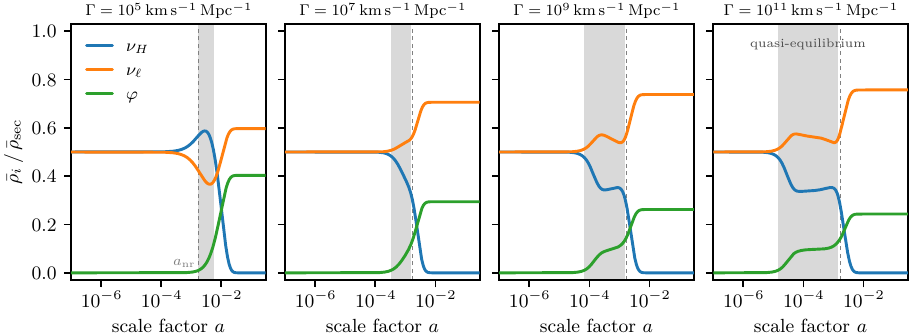}
\caption{Energy fractions of the three species within the decaying sector for four values of the rest-frame decay
rate $\Gamma$, at $m_{\nuH} = 0.3$\,eV. The cosmology is $\omega_b = 0.022032$, $\omega_{\rm cdm} = 0.12$ and $h = 0.67$. The sector starts as $\nuH+\nul$
with an empty $\varphi$. Decays populate $\varphi$, the inverse decay switches on, and the three species stay close to detailed
balance (shaded) until the parent becomes non-relativistic. The dotted line marks $a_{\rm nr}$, where the mean
momentum of the parent equals its mass.}
\label{fig:bg}
\end{figure}

Figure~\ref{fig:bg} shows the energy fractions of the three species. The important point is that the parent does not
simply decay away. As soon as the scalar is populated, the inverse decay holds the parent close to its equilibrium
abundance, and what finally removes it is that it becomes non-relativistic, since the inverse decay is then
kinematically forbidden. This means that the epoch of the decay is set by the mass and not by the decay rate: when
$\Gamma$ exceeds the Hubble rate at $a_{\rm nr}$ by about an order of magnitude, half of the parents have decayed at
$a \simeq 0.9\,a_{\rm nr}$, almost independently of $\Gamma$. Above this threshold the background does not depend on $\Gamma$, and all remaining effects
of a larger $\Gamma$ come from the perturbations, i.e.\ from the isotropisation. The occupations of the daughters are
far from the Maxwell--Boltzmann limit: at small momenta the neutrino daughter reaches the Pauli limit, $\bar f_{\nul}
\simeq 1$, and the scalar reaches occupations above 100, so quantum statistics cannot be neglected.

\subsection{Building the ladder}
\label{sec:ladder:ladder}

\begin{figure}[t]
\centering
\includegraphics[width=\textwidth]{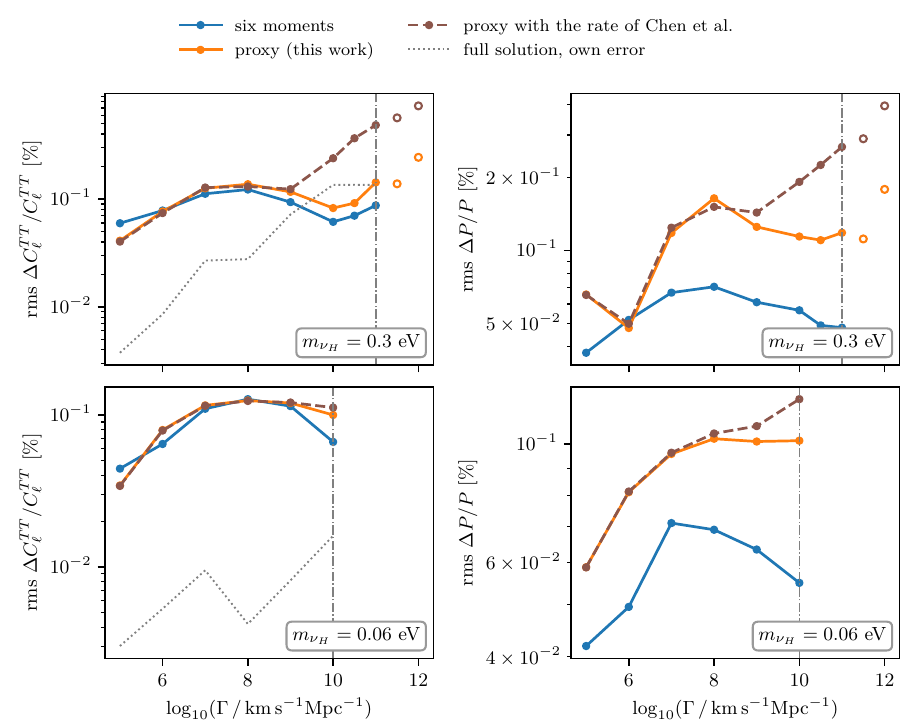}
\caption{Root-mean-square relative difference in $C_\ell^{TT}$ (left) and in the matter power spectrum (right) between
the approximations and the full solution, as a function of the decay rate, for $m_{\nuH} = 0.3$\,eV (top) and
0.06\,eV (bottom). The vertical line marks the largest $\Gamma$ where the full solution was computed. Above it the
reference is the six-moment solution (open symbols). The dotted line (left) is the error of the full solution
itself in $C_\ell^{TT}$, estimated from a solution with half the momentum resolution and assuming second-order
convergence.}
\label{fig:ladder}
\end{figure}

Figure~\ref{fig:ladder} compares the two approximations with the full solution over seven decades in $\Gamma$. The
six-moment description and the proxy agree with the full solution to about 0.1\% in both $C_\ell^{TT}$ and the
matter power spectrum wherever the full solution has been computed. This is well below the cosmic variance of
individual bandpowers. Above $\Gamma\sim10^9\,\kms$ at 0.3\,eV the differences are of the same size as the error of
the full solution itself, so there the comparison cannot distinguish the approximations from each other. At smaller
$\Gamma$, and at 0.06\,eV, the full solution is about ten times more accurate, so the differences of about 0.1\% are
those of the approximations. The full
solution itself converges at an order between two and four in the daughter momentum spacing. Its own error is shown
as the dotted line, where we have assumed second order to be conservative.

The cost differs by orders of magnitude (table~\ref{tab:cost}). At large $\Gamma$ the cost of the full solution is
nearly proportional to $\Gamma$, since both the number of daughter bins and the number of time steps grow with
$\Gamma$. The most expensive spectrum we have computed, at $\Gamma = 10^{10}\,\kms$ and $m_{\nuH} = 0.06$\,eV, took 8.3 days on a
64-core node, or about 12\,700 core-hours. At large $\Gamma$ the moments reduce the cost by one to two orders of
magnitude, and the proxy by another two. The cost of the proxy also grows with $\Gamma$, since its background is solved with the full
collision term, but much more slowly.

\begin{table}[b]
\centering
\begin{tabular}{rlrrr}
\cmidrule[\heavyrulewidth](lr){2-5}
 & $\log_{10}(\Gamma/\kms)$ & full solution & six moments & proxy \\
\cmidrule(lr){2-5}
$m_{\nuH} = 0.3$\,eV & 5 & 3.3 & 1.2 & 0.024 \\
 & 7 & 6.6 & 1.6 & 0.020 \\
 & 9 & 61 & 4.0 & 0.059 \\
 & 10 & 680 & 15 & 0.20 \\
 & 11 & 7300 & 110 & 0.69 \\
 & 12 & -- & 740 & 2.2 \\
\cmidrule(lr){2-5}
$m_{\nuH} = 0.06$\,eV & 9 & 1600 & 23 & 0.33 \\
 & 10 & 12\,700 & 130 & 0.97 \\
\cmidrule[\heavyrulewidth](lr){2-5}
\end{tabular}
\caption{Cost of one lensed CMB and matter power spectrum in core-hours of an Intel Xeon Platinum 8358 CPU at
2.6\,GHz. The full solution and the moments were computed on nodes with 64 such cores, and their cost is 64 times the
wall-clock time. The cost of the proxy is that of one core, converted from timings on another CPU and accurate to
about 20\%. The full solution was not attempted at $\Gamma = 10^{12}\,\kms$.}
\label{tab:cost}
\end{table}

At large $\Gamma$ the proxy can be used with two different rates, and figure~\ref{fig:ladder} shows that the choice
matters. With the rate of equation~\eqref{eq:proxyrate} the error stays at about 0.1\%, while with the rate of
ref.~\cite{Chen:2022idm} it grows to 0.5\% at $\Gamma = 10^{11}\,\kms$. The excess is
concentrated at $\ell = 30$--$800$, which is the signature of a rate that is wrong in normalisation when these scales
enter the horizon. Still, the CMB spectra computed with the rate of ref.~\cite{Chen:2022idm} are within half a per
cent of the full solution, so the constraints of ref.~\cite{Chen:2022idm} are not far from what a full computation
would give.

\subsection{The isotropisation rate}
\label{sec:ladder:rate}

\begin{figure}[t]
\centering
\includegraphics[width=\textwidth]{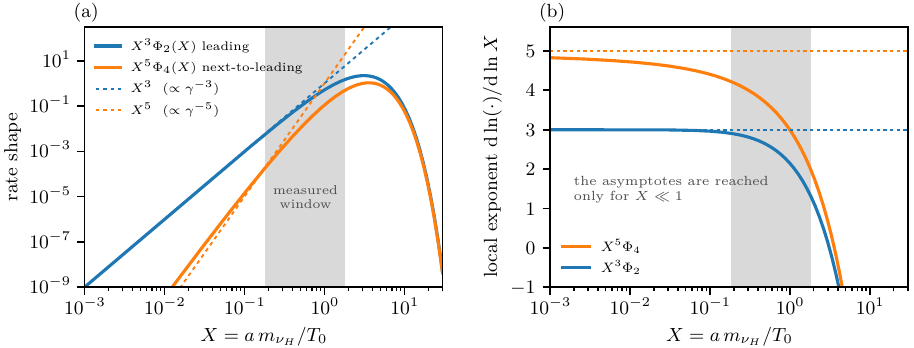}
\caption{(a) The two terms of the isotropisation rate, $X^3\Phi_2(X)$ and $X^5\Phi_4(X)$, compared with their limits
for $X\to0$, which are the $\gamma^{-3}$ and $\gamma^{-5}$ rates of the literature. (b) Their local logarithmic slope.
The shaded band is the range of $X$ where the rate can be measured from the full solution.}
\label{fig:shapes}
\end{figure}

Figure~\ref{fig:shapes} shows the two terms of the rate. The limits $\gamma^{-3}$ and $\gamma^{-5}$ are only reached
for $X\ll1$. In the window where the rate can be measured neither term is a power law, and the effective power of the
next-to-leading term over the window is 3.4 and not 5. Thus, a
measurement in this window cannot be compared with either pure power, and we compare it with the integrals instead.

\begin{figure}[t]
\centering
\includegraphics[width=\textwidth]{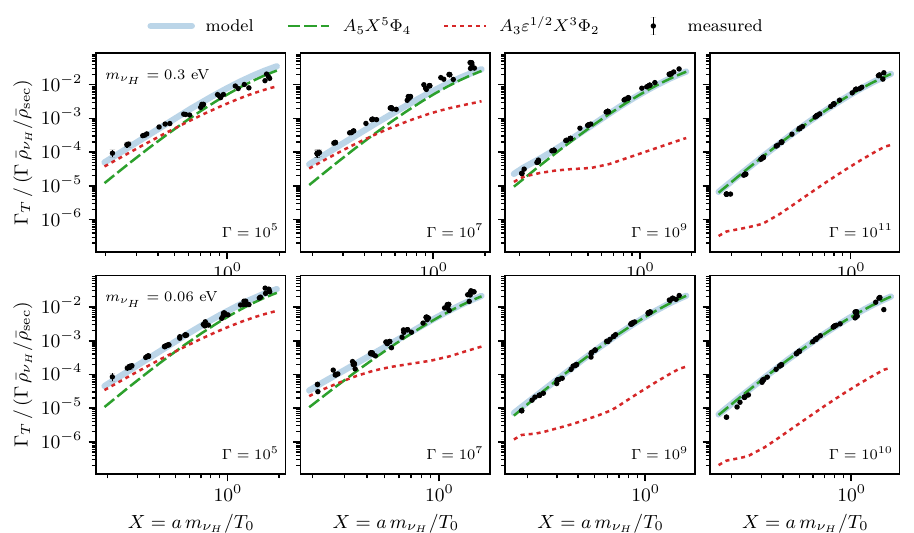}
\caption{The measured isotropisation rate (points) against the model of
equation~\eqref{eq:proxyrate} (band), with the two terms shown separately, for $m_{\nuH} = 0.3$\,eV (top) and
0.06\,eV (bottom) and four values of $\Gamma$ (in $\kms$) each. The energy fraction of the parent is divided out.}
\label{fig:ratefit}
\end{figure}

Figure~\ref{fig:ratefit} shows the measured rate at both masses and four values of $\Gamma$,
together with equation~\eqref{eq:proxyrate}. One set of amplitudes is used for all of them, calibrated on 151
measurements from 22 solutions with $\Gamma$ between $10^5$ and $10^{11.5}\,\kms$. Both terms are needed: without the leading term the relative
scatter grows from 26\% to 36\%, and the leading term alone falls far below the measured rate at large $\Gamma$. The leading term needs the factor $\varepsilon^{1/2}$, i.e.\ it switches off as the square root of the
departure from detailed balance, and the fit gives $A_3 = 0.074$ and $A_5 = 0.55$.

The figure also shows how the dispute between $\gamma^{-3}$ and $\gamma^{-5}$ is resolved. At $\Gamma = 10^5\,\kms$
the sector is far from detailed balance and the two terms are comparable. However, $\varepsilon$ falls by four orders
of magnitude over the ladder, and already at $\Gamma=10^9\,\kms$ the leading term is
negligible at both masses. The isotropisation only affects the CMB when $\Gamma$ is large, and there the
next-to-leading term, the one with the $\gamma^{-5}$ limit, is by far the most important. In this sense
ref.~\cite{Barenboim:2020vrr} is right, with two qualifications: the rate is not a power of $\gamma$ in the relevant
window, and the normalisation of the next-to-leading term is about half of the derived one, $A_5 = 0.55$ instead of
unity. The derivation assumes Maxwell--Boltzmann statistics and the same relative perturbation in all three species,
and the second assumption is the one we expect to fail, since the parent and the daughters do not share the same
perturbation during the decay.

\subsection{CMB spectra}
\label{sec:ladder:cmb}

\begin{figure}[t]
\centering
\includegraphics[width=\textwidth]{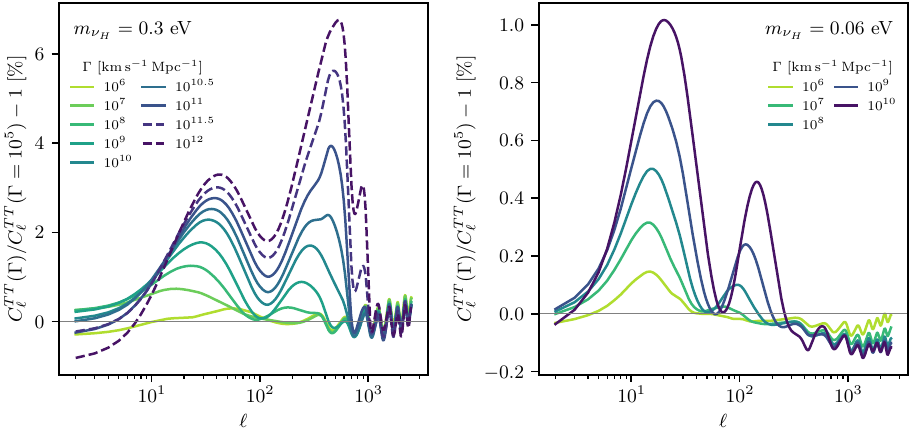}
\caption{The effect of isotropisation on the CMB temperature spectrum: $C_\ell^{TT}$ relative to the solution with
$\Gamma = 10^5\,\kms$, for $\Gamma$ increasing from $10^{6}$ (light) to $10^{12}\,\kms$ (dark; $10^{10}\,\kms$ at 0.06\,eV), at $m_{\nuH} =
0.3$\,eV (left) and 0.06\,eV (right). Dashed lines are computed with six moments, above the largest $\Gamma$ of the
full solution.}
\label{fig:signal}
\end{figure}

Figure~\ref{fig:signal} shows what the isotropisation does to the temperature spectrum. Above about $10^7\,\kms$ for 0.3\,eV and $10^6\,\kms$ for 0.06\,eV the background no longer depends on
$\Gamma$, so the change of the spectrum with $\Gamma$ there is the effect of the isotropisation alone. At $m_{\nuH} = 0.3$\,eV the spectrum is enhanced by up to several per cent at $\ell\simeq20$--60
and $\ell\simeq200$--1000 for $\Gamma \gtrsim 10^{10}\,\kms$, which is the well-known effect of removing the
anisotropic stress of the neutrinos~\cite{Bashinsky:2003tk,Hannestad:2004qu}. The enhancement stops above
$\ell\simeq1000$. The reason is that
$\Gamma_T/\mathcal{H}$ grows very quickly with $a$, so free-streaming is switched off at a fairly well-defined time,
and only modes that are close to the horizon at that time are affected. At $m_{\nuH} = 0.06$\,eV the parent is still
relativistic at recombination ($\gamma\approx9$), the isotropisation is much slower and the effect is at most about 1\%.
Larger rates are then needed to see it, and in section~\ref{sec:data} we find that current data is sensitive to
$\Gamma \sim 10^{12}$--$10^{13}\,\kms$ at $m_{\nuH} = 0.05$\,eV.

%==========================================================================================================
\section{Results II: constraints from cosmological data}
\label{sec:data}

The main result of this section is a bound on the decay rate with Planck on all scales. When ACT and SPT replace
Planck on small scales, the data instead shows a mild preference for $\Gamma \approx 6\times10^{12}\,\kms$, where the
neutrinos are isotropised before recombination. This preference is due to ACT and to Planck at $\ell<1000$, while
SPT disfavours it.

\subsection{Data}

We use two combinations of data, both of which are described in more detail in
refs.~\cite{Schoneberg:2026eys,SPT-3G:2025bzu}. All likelihoods are implemented in Cobaya~\cite{Torrado:2020dgo}.
\begin{itemize}
\item \dsP{}: the Planck 2018 low-$\ell$ TT and EE likelihoods~\cite{Planck:2019nip}, the high-$\ell$
  TT, TE and EE CamSpec likelihood of the Planck PR4 maps~\cite{Efstathiou:2019mdh,Rosenberg:2022sdy}, and
  the Planck PR4 lensing~\cite{Carron:2022eyg}, together with the baryon acoustic oscillations of DESI
  DR2~\cite{DESI:2025zgx} and the Pantheon+ supernovae~\cite{Scolnic:2021amr,Brout:2022vxf}, uncalibrated.
\item \dsS{}: the CMB data of SPT, Planck and ACT, combined as in
  refs.~\cite{AtacamaCosmologyTelescope:2025blo,SPT-3G:2025bzu}, with the same DESI and Pantheon+ data. The
  Planck low-$\ell$ TT likelihood is as before, while the low-$\ell$ EE likelihood is built on the SRoll2
  maps~\cite{Delouis:2019bub,Pagano:2019tci}. CamSpec is restricted to $\ell<1000$ in TT and $\ell<600$ in TE and EE,
  and the small scales are left to ACT DR6~\cite{AtacamaCosmologyTelescope:2025blo} and SPT-3G
  D1~\cite{SPT-3G:2025bzu}, both in their foreground-marginalised forms~\cite{Balkenhol:2024obe,Balkenhol:2024sbv}.
  The CMB lensing is that of ACT DR6 combined with Planck PR4~\cite{ACT:2023dou,ACT:2023kun,Carron:2022eyg}
  and that of SPT-3G~\cite{SPT-3G:2024atg}. This is the baseline data of the $H_0$ World
  Cup~\cite{Schoneberg:2026eys}.
\end{itemize}

\subsection{Model and priors}

We assume normal ordering with a massless lightest neutrino, so the masses are fixed by the mass
splittings~\cite{Esteban:2024eli}: $m_3 = 0.05$\,eV and $m_2 = 0.0087$\,eV, with $\sum m_\nu = 0.059$\,eV. The
decaying neutrino is $\nu_3$, the daughter neutrino is the massless $\nu_1$, and $\nu_2$ is a standard massive
neutrino. With a massless daughter there is no phase-space suppression of the decay~\cite{Chen:2022idm}. The
parent and the daughter start with thermal distributions and the scalar is empty. We use the proxy of
section~\ref{sec:numerics:tiers}, the non-linear corrections of HMcode~\cite{Mead:2020vgs}, and sample the six
$\Lambda$CDM parameters $\omega_b$, $\omega_{\rm cdm}$, $H_0$, $\ln(10^{10}A_s)$, $n_s$ and $\tau_{\rm reio}$,
$\log_{10}(\Gamma/\kms)$ in $[-2,14]$, and the nuisance parameters of the likelihoods. At $\log_{10}\Gamma=-2$ the neutrino is stable on cosmological time scales. Since the
effects of $\Gamma$ span many decades, the emulator is trained with a prior that is flat in $\log_{10}\Gamma$. However,
the likelihood is almost flat over many decades, so a limit with a prior flat in $\log_{10}\Gamma$ depends on the
arbitrary lower boundary of the prior. We therefore quote the Bayesian constraints for a prior that is flat in
$\Gamma$, which at a fixed mass is a prior flat in the square of the coupling. We obtain them by sampling the emulator with $\ln\Gamma$ added to its log-posterior, which changes the prior from flat
in $\log_{10}\Gamma$ to flat in $\Gamma$.

\subsection{Emulating the likelihood}

\begin{table}[t]
\centering
\begin{tabular}{lrr}
\cmidrule[\heavyrulewidth](lr){1-3}
 & \dsP{} & \dsS{} \\
\cmidrule(lr){1-3}
one evaluation, median [core-seconds] & 155 & 475 \\
range over $\log_{10}\Gamma$ [core-seconds] & 120--270 & 360--500 \\
evaluations in the training & 47\,205 & 47\,220 \\
core-hours of the evaluation batches & 3100 & 7300 \\
wall-clock time of the training [hours] & 24 & 40 \\
cores used & 144 & 192 \\
evaluations in the 1D profile & 3409 & 7141 \\
evaluations in the 2D profile & 9736 & 14\,369 \\
\cmidrule[\heavyrulewidth](lr){1-3}
\end{tabular}
\caption{The cost of the analysis, from the logs of \CLiENT{}. All evaluations are of the true likelihood
(\CLASSpp{} with the proxy and Cobaya) on Intel Xeon Gold 6248R CPUs at 3.0\,GHz, one core each. The range is that of the
median time in bins of $\log_{10}\Gamma$. The core-hours are the number of cores times the wall-clock time of the
batches, so they include the time a core waits for the slowest evaluation of its batch.}
\label{tab:client}
\end{table}

One evaluation of the likelihood is expensive, even with the proxy. In our runs the median was 155 core-seconds with
\dsP{} and 475 core-seconds with \dsS{}, whose small-scale CMB data requires the spectra to higher multipoles and with
higher precision (table~\ref{tab:client}). In bins of $\log_{10}\Gamma$ the median varies from about 120 to 270
core-seconds with \dsP{} and from 360 to 500 core-seconds with \dsS{}. With \dsP{} it is largest above
$\log_{10}\Gamma\approx9$, where the background becomes more expensive. A Metropolis--Hastings analysis needs of the order of
$10^5$ evaluations, and even with eight chains in parallel each chain must take more than $10^4$ steps one after the
other. Nor can one evaluation be made much faster with more cores. On the CPU of table~\ref{tab:cost}, and converted
in the same way as the proxy, an evaluation at the best fit of \dsS{} takes about 490 seconds on one core and 260
seconds on three, which means that about 150 seconds of it does not parallelise. Of these, about 110 seconds are the
background of the decaying sector, which is solved serially. A Monte Carlo
analysis with the true likelihood would thus take weeks to months of wall-clock time.

Instead we use \CLiENT{}~\cite{Janken:2025wlq}, which emulates the likelihood itself with a neural network, and train
one emulator for each combination of data on about 47\,000 evaluations of the true likelihood. The training starts from
a Latin hypercube, adds points from the posterior at a high temperature, and ends with ten batches of points sampled
from the posterior itself, which correct the emulator where the posterior is. Table~\ref{tab:client} gives the cost.
As a check we have computed the true likelihood at 500 posterior samples of each final emulator. Weighting the samples
with the ratio of the true to the emulated likelihood leaves almost all of them effective, and moves no parameter by
more than 0.01 standard deviations. With a prior flat in $\Gamma$ the posterior lies where the emulators were trained
less, and we have repeated the check there (with 300 samples for \dsS{}). For \dsP{} the difference between the true and the emulated
$\ln\mathcal{L}$ is $0.00\pm0.29$, 461 of 500 samples remain effective, and the 95\% limit on $\Gamma$ moves by 5\%,
which is the size of the sampling noise of 500 samples. For \dsS{} the difference is $0.01\pm0.07$, 299 of 300
samples remain effective, and the quantiles of $\log_{10}\Gamma$ move by less than 0.005. The posteriors are sampled from the emulators with an affine-invariant ensemble
sampler, which evaluates the emulator $5\times10^6$ times in about a minute.

The profile likelihoods are computed on a grid in $\log_{10}\Gamma$, which is refined around $\log_{10}\Gamma = 12.5$. At each node the emulator is first maximised over all other parameters, and the result is then
refined with the true likelihood, in the same way as with an emulator of the observables~\cite{Nygaard:2022wri} or
with the Boltzmann solver directly~\cite{Holm:2023uwa}. All profile values and $\chi^2$ values quoted below are thus computed with
\CLASSpp{} and Cobaya. The true likelihood is not perfectly smooth, and scatters by a few hundredths in $\chi^2$ along short lines in
parameter space, which limits how precisely a node can be refined.

\subsection{Posteriors}

\begin{figure}[t]
\centering
\includegraphics[width=\textwidth]{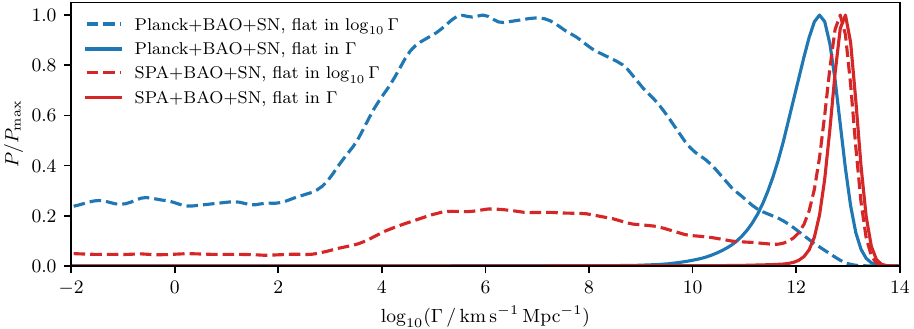}
\caption{The marginalised posterior of $\log_{10}\Gamma$ for the two combinations of data, with a prior that is flat in
$\Gamma$ (solid) and in $\log_{10}\Gamma$ (dashed). The two priors give very different posteriors, since the
likelihood is almost flat over many decades of $\Gamma$, and there the posterior is set by the volume of the prior. A
prior flat in $\log_{10}\Gamma$ gives each decade the same weight, while a prior flat in $\Gamma$ puts nearly all of
its weight in the largest decade that the data still allows.}
\label{fig:posterior}
\end{figure}

\begin{figure}[t]
\centering
\includegraphics[width=\textwidth]{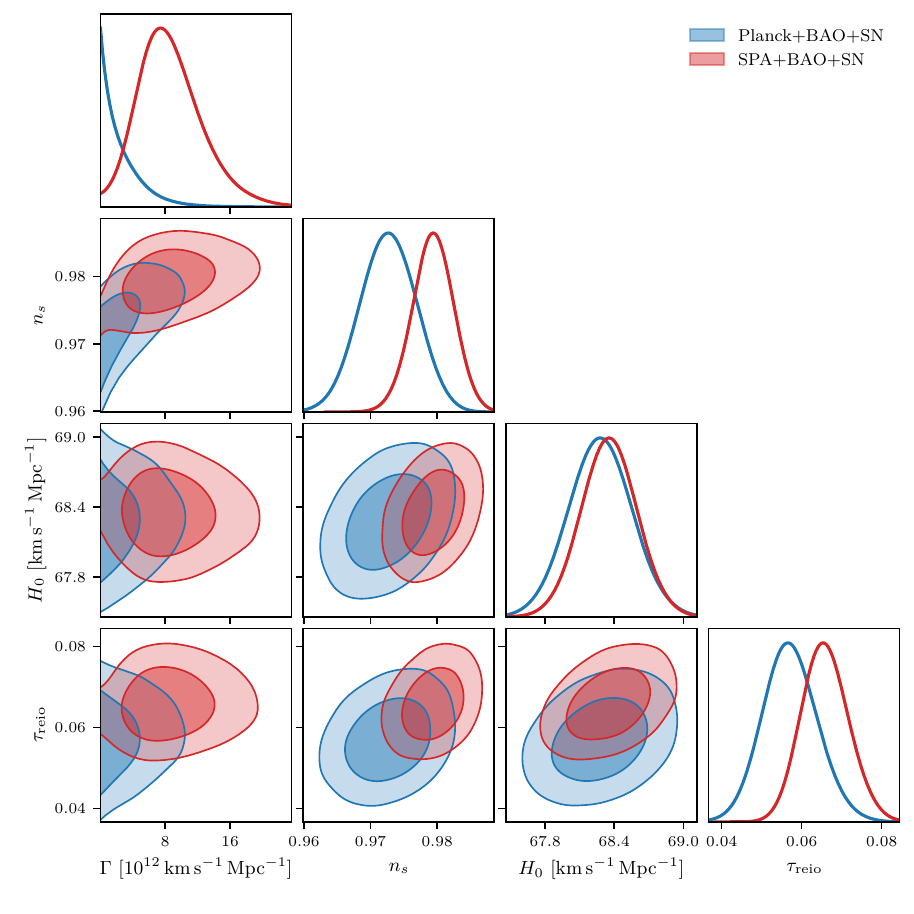}
\caption{One- and two-dimensional marginalised posteriors of $\Gamma$, $n_s$, $H_0$ and $\tau_{\rm reio}$ with a prior
flat in $\Gamma$. The contours enclose 68\% and 95\% of the posterior.}
\label{fig:corner}
\end{figure}

\begin{table}[t]
\centering
\small
\setlength{\tabcolsep}{2.5pt}
\begin{tabular}{lcccc}
\cmidrule[\heavyrulewidth](lr){1-5}
 & \multicolumn{2}{c}{\dsP{}} & \multicolumn{2}{c}{\dsS{}} \\
\cmidrule(lr){2-3}\cmidrule(lr){4-5}
flat prior in & $\Gamma$ & $\log_{10}\Gamma$ & $\Gamma$ & $\log_{10}\Gamma$ \\
\cmidrule(lr){1-5}
$\Gamma\,[10^{12}\,\kms]$ & $< 8.0$ & -- & $8.2^{+4.3}_{-3.3}$ & -- \\
$\tau_0\,[10^{6}\,\mathrm{s}]$ & $> 3.8$ & -- & $3.8^{+2.6}_{-1.3}$ & -- \\
$\log_{10}(\Gamma/\kms)$ & $< 12.9$ & $< 10.6$ & $12.91^{+0.18}_{-0.23}$ & $< 13.0$ \\
$\omega_b$ & $0.02225 \pm 0.00012$ & $0.02228 \pm 0.00012$ & $0.02242 \pm 0.00009$ & $0.02243 \pm 0.00009$ \\
$\omega_{\rm cdm}$ & $0.11833 \pm 0.00061$ & $0.11815 \pm 0.00063$ & $0.11845 \pm 0.00058$ & $0.11821 \pm 0.00061$ \\
$H_0\,[\kms]$ & $68.28 \pm 0.27$ & $68.29 \pm 0.28$ & $68.35 \pm 0.24$ & $68.39 \pm 0.25$ \\
$\ln(10^{10}A_s)$ & $3.042 \pm 0.014$ & $3.042 \pm 0.014$ & $3.061 \pm 0.011$ & $3.062 \pm 0.011$ \\
$n_s$ & $0.9727 \pm 0.0042$ & $0.9674 \pm 0.0034$ & $0.9794 \pm 0.0031$ & $0.9750 \pm 0.0040$ \\
$\tau_{\rm reio}$ & $0.0571 \pm 0.0069$ & $0.0564 \pm 0.0068$ & $0.0659 \pm 0.0059$ & $0.0653 \pm 0.0060$ \\
\cmidrule[\heavyrulewidth](lr){1-5}
\end{tabular}
\caption{Marginalised constraints with a prior flat in $\Gamma$ and in $\log_{10}\Gamma$. Upper and lower limits are
one-sided at 95\%, and the intervals for \dsS{} with a prior flat in $\Gamma$ are the median with the 68\% interval
(99\% of this posterior lies at $\log_{10}\Gamma>12$). With a prior flat in $\log_{10}\Gamma$ the \dsS{} posterior is
bimodal, with 30\% in the peak at $\log_{10}\Gamma\approx12.9$. The other parameters are given as mean and standard
deviation.}
\label{tab:params}
\end{table}

Figures~\ref{fig:posterior} and~\ref{fig:corner} and table~\ref{tab:params} show the posteriors. With \dsP{} and a prior flat in $\Gamma$ we
find
\begin{equation}
  \Gamma < 8.0\times10^{12}\,\kms, \quad\text{i.e.}\quad \tau_0 > 3.8\times10^{6}\,\mathrm{s}
  \qquad (95\%,\ m_{\nuH} = 0.05\,\mathrm{eV}).
  \label{eq:bound}
\end{equation}
For Majorana neutrinos this is a bound $g < 2.1\times10^{-10}$ on the coupling, and for Dirac neutrinos
$g < 4.1\times10^{-10}$. For comparison, ref.~\cite{Chen:2022idm} found $\tau_0 \gtrsim 1.5\times10^6$\,s for the same
mass and a massless daughter with Planck 2018 data. Laboratory and astrophysical bounds are usually quoted as
$\tau_0/m_{\nuH}$, and the bound~\eqref{eq:bound} corresponds to $\tau_0/m_{\nuH} > 7.7\times10^7$\,s/eV. For $\nu_3$, long-baseline and
atmospheric data gives $\tau_3/m_3 > 2.4\times10^{-11}$\,s/eV at 90\%~\cite{Ternes:2024qui} and
$9.3\times10^{-11}$\,s/eV at 99\%~\cite{Gonzalez-Garcia:2008mgl}, and high-energy astrophysical neutrinos give
$\tau_3/m_3 \gtrsim 20$--130\,s/eV at 95\% if the flavour composition at the source is fixed~\cite{Valera:2024buc}. The
solar~\cite{SNO:2018pvg} and SN1987A~\cite{Frieman:1987as,Martinez-Mirave:2024hfd} bounds apply to $\nu_1$ and $\nu_2$,
and not to the decay of $\nu_3$. These bounds only assume that the decay products escape detection. However,
the cosmological bound relies on the model of section~\ref{sec:model} and on the cosmological model. With a prior flat in $\log_{10}\Gamma$ the posterior has a broad maximum at
$\log_{10}\Gamma\approx6$ and the 95\% limit is $\log_{10}\Gamma<10.6$. The two priors give such different results
because the likelihood is almost flat over many decades, so a prior flat in $\Gamma$ puts nearly all of its weight at
the largest values that are still allowed. This also means that the bound~\eqref{eq:bound} sits where the likelihood is
already falling steeply, as the profile likelihood below shows.

The bound~\eqref{eq:bound} can be translated to other masses of the parent. At these decay rates the isotropisation is
due to the next-to-leading term of equation~\eqref{eq:proxyrate}, which is proportional to $\Gamma X^5\Phi_4(X)$. Since
$\Gamma_T/H$ grows roughly as $a^6$, the data constrain the epoch at which the neutrinos stop free-streaming, and at the
bound this happens at $z\approx2300$, where $X\approx0.13$. Keeping this epoch fixed gives
\begin{equation}
  \tau_0 \gtrsim 3.8\times10^{6}\,\mathrm{s}\,\left(\frac{m_{\nuH}}{0.05\,\mathrm{eV}}\right)^{4.3}
  \label{eq:massscaling}
\end{equation}
for $0.03\,\mathrm{eV}\lesssim m_{\nuH}\lesssim0.1\,\mathrm{eV}$, with a power that decreases slowly towards larger
masses. The power is smaller than 5, since the local power of $X^5\Phi_4(X)$ only approaches 5 for $X\ll1$
(figure~\ref{fig:shapes}b). The bound of ref.~\cite{Chen:2022idm} contains the same function, evaluated at
$X = 0.12\,(m_{\nuH}/0.05\,\mathrm{eV})$, and the authors also note that it scales more closely as $m_{\nuH}^4$ than as
$m_{\nuH}^5$.

Note that the bound~\eqref{eq:bound} and its scaling~\eqref{eq:massscaling} only hold in the limit of a strictly
massless daughter. For a massive daughter the phase-space suppression of the decay must be accounted for, and
ref.~\cite{Chen:2022idm} found that it makes the bound almost independent of the mass of the parent below 0.1\,eV.
Since the mass splittings fix all masses when the lightest neutrino is massless, a parent mass other than about
0.05\,eV, or 0.0087\,eV for the decay of $\nu_2$, implies a massive daughter.

With \dsS{} the posterior is bimodal for a prior flat in $\log_{10}\Gamma$: 70\% is on the same broad plateau, and 30\%
is in a narrow peak at $\log_{10}\Gamma\approx12.9$. With a prior flat in $\Gamma$ the peak contains 99\% of the
posterior. In the peak the spectral index is larger, $n_s\approx0.979$ compared with 0.973 on the plateau
(figure~\ref{fig:profile2d}). The strongly interacting mode of self-interacting neutrinos shifts $n_s$ the other way:
there free-streaming only starts close to matter--radiation equality~\cite{Kreisch:2019yzn}, and the spectral index
is smaller~\cite{Oldengott:2017fhy}. Since the posterior in the peak is shaped by the prior, the profile likelihood is the better way to
judge how much the data prefers it.

\subsection{Profile likelihoods}
\label{sec:data:profiles}

\begin{figure}[t]
\centering
\includegraphics[width=\textwidth]{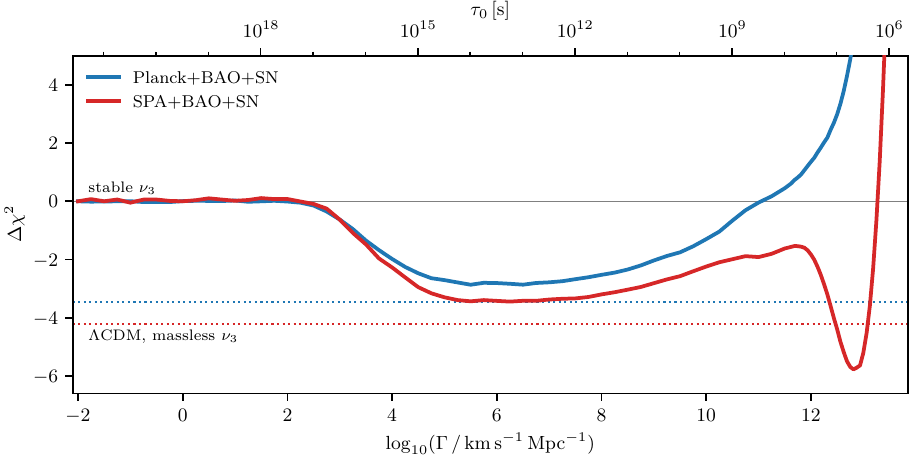}
\caption{Profile likelihoods of $\log_{10}\Gamma$ for the two combinations of data, relative to a stable neutrino
($\log_{10}\Gamma=-2$). The dotted lines are the best fits of $\Lambda$CDM with a massless $\nu_3$, in the same colours,
and the upper axis is the rest-frame lifetime $\tau_0 = 1/\Gamma$. All values are computed with the true likelihood.}
\label{fig:profiles}
\end{figure}

The profile likelihoods are shown in figure~\ref{fig:profiles}. Both profiles share the same structure at small
$\Gamma$ and differ at large $\Gamma$, so two features must be explained.

The first one is the improvement at small, but non-zero, decay rates. Going from a stable neutrino to $\Gamma\sim10^{5}$--$10^{8}\,\kms$
improves the fit by $\Delta\chi^2 = -2.9$ with \dsP{} and $-3.5$ with \dsS{}. The improvement requires that $\nu_3$ has
actually decayed well before the redshifts probed by BAO and lensing: at $\Gamma = 10^4\,\kms$, a rest-frame lifetime of
about 100\,Myr, half of the $\nu_3$ have decayed at $z\approx30$, and above $\Gamma\approx10^6\,\kms$ half have
decayed at $z\approx100$, independently of $\Gamma$, around the time when they become non-relativistic and the inverse
decay is no longer possible. In this whole range the decay happens after recombination, and the main effect is that the mass of $\nu_3$
is converted into radiation. This improvement is nothing but the preference of the data for a smaller neutrino mass:
the individual likelihoods that improve are the ones that improve when the mass of $\nu_3$ is set to zero in
$\Lambda$CDM, mainly DESI and the high-$\ell$ Planck data (the low-$\ell$ EE data with \dsS{}), and by similar
amounts, while Pantheon+ and the low-$\ell$ TT data prefer the mass in both cases. The decay recovers about 80\% of
the improvement of the massless case. It does not recover all of it, since the neutrino has its mass until it decays,
and part of the suppression of the lensing potential remains. This is the same preference for less neutrino mass that has been
found with DESI~\cite{Craig:2024tky,Green:2024xbb,Elbers:2025vlz}, and we do not consider it evidence for a decay.

The second feature is what happens at large $\Gamma$. With \dsP{} the profile rises above $\log_{10}\Gamma\approx10$, and it is mainly the high-$\ell$ Planck likelihood
that makes it rise. At these rates the neutrinos are isotropised before recombination, which the
small-scale Planck data does not allow. We do not convert the profile into a confidence interval, since the
usual thresholds in $\Delta\chi^2$ assume a likelihood that is Gaussian in some parametrisation of $\Gamma$, which
this one is not~\cite{Planck:2013nga,Herold:2024enb}.

With \dsS{} the profile has a second and deeper minimum at $\log_{10}\Gamma = 12.81$, i.e.\ $\Gamma =
6.5\times10^{12}\,\kms$ or $\tau_0 = 4.8\times10^6$\,s. It improves the fit by $\Delta\chi^2 = -5.8$ compared with
a stable neutrino, by $-2.3$ compared with the minimum at small $\Gamma$ and by $-1.6$ compared with $\Lambda$CDM with a
massless $\nu_3$, for one additional parameter. Compared with the minimum at small $\Gamma$, the peak is preferred by ACT DR6, the Planck data at
$\ell < 1000$ and the ACT DR6 and Planck PR4 lensing, and disfavoured by SPT-3G D1.
Above $\log_{10}\Gamma = 13$ the peak is closed by the Planck data at $\ell<1000$ and by SPT. With \dsP{} the
profile at the same $\Gamma$ is 8.4 above its minimum, almost entirely due to the high-$\ell$ Planck
likelihood, which favours the peak with $\ell<1000$ and disfavours it with $\ell \geq 1000$. We have checked that
\dsP{} has no hidden peak at this $\Gamma$: restarting the profile around the peak from the best fit of \dsS{} returns
the same profile within 0.1 in $\chi^2$.

The preference of \dsS{} for $\Gamma\approx6\times10^{12}\,\kms$ is thus a preference of ACT, and of
Planck at $\ell<1000$, for neutrinos that are isotropised before recombination, together with a larger $n_s$.
It is not the strongly interacting mode of self-interacting neutrinos~\cite{Kreisch:2019yzn,
AtacamaCosmologyTelescope:2025nti}, whose shift of $n_s$ has the opposite sign. With $\Delta\chi^2 = -2.3$ compared with the minimum at small $\Gamma$, and $-5.8$ compared with a stable
neutrino, for one additional parameter, this is a mild preference, and the full Planck data and SPT both disfavour
it.

\begin{figure}[t]
\centering
\includegraphics[width=\textwidth]{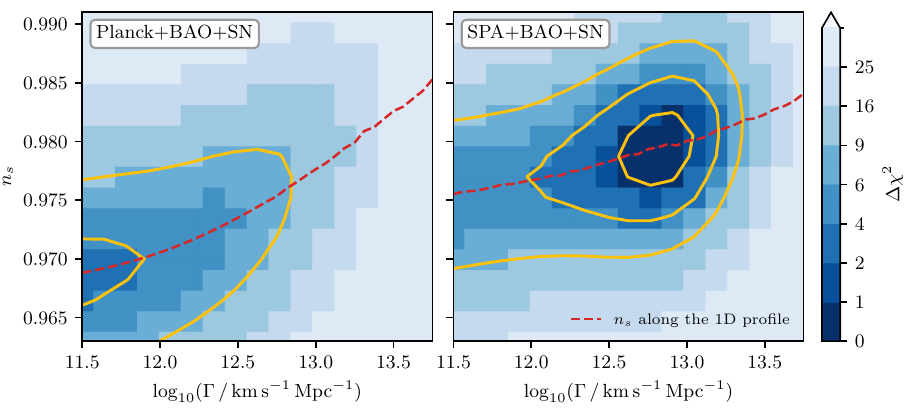}
\caption{Two-dimensional profile likelihood of $\log_{10}\Gamma$ and $n_s$ around the peak, relative to the best fit of
each combination of data, with contours at $\Delta\chi^2 = 1$, 4 and 9. The dashed line is $n_s$ along the
one-dimensional profile. All values are computed with the true likelihood.}
\label{fig:profile2d}
\end{figure}

Figure~\ref{fig:profile2d} shows the profile in the plane of $\log_{10}\Gamma$ and $n_s$ around the peak. Its minimum
over $n_s$ agrees with the one-dimensional profile to about 0.1 in $\chi^2$ at all $\Gamma$, so the one-dimensional
profile has not missed a better fit at a different $n_s$. In both combinations of data the valley of the profile
moves to a larger $n_s$ as $\Gamma$ grows. With \dsS{} the peak is a closed region at $n_s\approx0.979$, and the
contour at $\Delta\chi^2=4$ is closed as well. With \dsP{} the valley instead rises monotonically with $\Gamma$, and
the region inside the contour at $\Delta\chi^2=1$ of \dsS{} lies more than 7 above the best fit of \dsP{}. The peak
is thus a feature of \dsS{} alone.

%==========================================================================================================
\section{Conclusions}
\label{sec:conclusions}

We have solved the Boltzmann equations of the decay $\nuH\leftrightarrow\nul+\varphi$, including the inverse
decay and the quantum statistics of all three particles, at the background and the perturbation level. The solution
uses a discretisation of the collision term that conserves number and energy to machine precision and vanishes
exactly at detailed balance, and an exponential integrator that removes the stiffness. The inverse decay keeps
the parent close to its equilibrium abundance until it becomes non-relativistic, so for fast decays the epoch of the
decay is set by its mass and not by the decay rate, and the occupations of the daughters are far from the
Maxwell--Boltzmann limit. From the full solution we have built two cheaper descriptions of the daughters, one with
a few momentum moments and one, the proxy, with one hierarchy per daughter and a relaxation-time collision term.
Both reproduce the CMB spectra of the full solution to about 0.1\% up to the largest decay rates where the full
solution can be computed, and at large decay rates the proxy is three to four orders of magnitude cheaper.

The measured isotropisation rate is described by two momentum integrals, which have the
$\gamma^{-3}$ and the $\gamma^{-5}$ rates of the literature as limits for an ultra-relativistic parent. Neither power is
correct where the rate can be measured. The first term switches off as the square root of the departure from detailed
balance, and at the decay rates that matter for the CMB the second term, with the $\gamma^{-5}$ limit, dominates. Its
normalisation is about half of the derived one. With the rate of ref.~\cite{Chen:2022idm} the CMB spectra are within
half a per cent of the full solution, so the constraints derived with it are not far from what a full computation
gives.

With Planck, DESI and Pantheon+ we find $\tau_0 > 3.8\times10^6$\,s for $m_{\nuH} = 0.05$\,eV and a massless
daughter, with a prior flat in the decay rate, which corresponds to $g < 2.1\times10^{-10}$ for Majorana neutrinos.
This is about 2.5 times stronger than the bound of ref.~\cite{Chen:2022idm} from Planck 2018 data. In terms of
$\tau_0/m_{\nuH} = 7.7\times10^7$\,s/eV it is more than
five orders of magnitude stronger than the bounds on the decay of $\nu_3$ from high-energy astrophysical neutrinos,
and about eighteen orders of magnitude stronger than those from long-baseline and atmospheric neutrinos, although it
depends more on the model. For other masses of the parent and a massless daughter the bound scales roughly as
$m_{\nuH}^{4.3}$, in agreement with ref.~\cite{Chen:2022idm}, while for a massive daughter the phase-space suppression
of the decay must be accounted for. With ACT and SPT replacing Planck on small scales, the best fit
moves to $\tau_0 \approx 5\times10^6$\,s, where the neutrinos are isotropised before recombination, with $\Delta\chi^2 =
-5.8$ compared with a stable neutrino, but only $-2.3$ compared with the best fit at small decay rates. This mild preference
is due to ACT and to Planck at $\ell<1000$, while SPT and Planck at $\ell \geq 1000$ disfavour it. At small, but
non-zero, decay rates, where $\nu_3$ decays between recombination and $z\approx30$, the fit also improves, for the
same reason that the data prefers less neutrino mass, and we do not consider this evidence for a decay.

\section*{Reproducibility}

The decaying neutrino is implemented in \CLASSpp{}. The full solution of section~\ref{sec:ladder}
was computed with commits \texttt{37f95e77} and \texttt{cbf98030}, the six moments with \texttt{cbf98030}, the rate
measurements of
section~\ref{sec:ladder:rate} with \texttt{cbf98030} and a development version of the same week, the proxy in
figure~\ref{fig:ladder} with \texttt{85deb9fc}, and the cost of the proxy in table~\ref{tab:cost} and all results
of section~\ref{sec:data} with \texttt{cb2255f4}.
These commits are on the main branch of the public repository,
\url{https://github.com/AarhusCosmology/CLASSpp_public}.

The analysis of section~\ref{sec:data} uses \CLiENT{}~\cite{Janken:2025wlq} at commit \texttt{918dc19} and
Cobaya~\cite{Torrado:2020dgo}. The run settings, the Cobaya input files and the scripts which produce the tables and
figures in this paper are publicly available, together with a description of how to reproduce the results, in the
branch \texttt{papers/2026-neutrino-decay} of the \CLiENT{} repository:
\url{https://github.com/AarhusCosmology/client-f/tree/papers/2026-neutrino-decay}.

\acknowledgments
We thank Georg Raffelt, Isabel Oldengott and Yvonne Wong for comments on the manuscript, and Emil Brinch Holm for
discussions. We acknowledge computing
resources from the Centre for Scientific Computing Aarhus (CSCAA).

%==========================================================================================================
\appendix

\section{Discretising the collision term}
\label{app:collision}

\begin{figure}[t]
\centering
\begin{tikzpicture}[x=0.84cm, y=1.35cm, >=stealth]
  \definecolor{nucol}{HTML}{1F77B4}
  \definecolor{phicol}{HTML}{FF7F0E}
  % the band of the parent bin, with the sub-intervals and their midpoint nodes
  \fill[black!8] (0.8,-0.13) rectangle (13.2,0.13);
  \draw[black!60] (0.8,-0.13) rectangle (13.2,0.13);
  \foreach \x in {1.9,4.3,6.7,9.1,11.5} \draw[nucol, densely dotted] (\x,-0.13) -- (\x,0.9);
  \foreach \x in {3.0,5.6,8.2,10.8} \draw[phicol, densely dotted] (\x,0.13) -- (\x,-0.9);
  \foreach \x in {1.35,2.45,3.65,4.95,6.15,8.65,9.95,11.15,12.35} \draw[fill=white] (\x,0) circle (2.2pt);
  \fill (7.45,0) circle (2.6pt);
  \node[below, align=center, font=\small] at (0.8,-0.15) {$\tfrac12(\epsilon_1-q_1)$};
  \node[below, align=center, font=\small] at (13.2,-0.15) {$\tfrac12(\epsilon_1+q_1)$};
  % the grid of the neutrino, q_2 increasing to the right
  \draw[->, nucol] (-0.2,1) -- (14.4,1) node[right] {$q_2$};
  \foreach \x in {1.9,4.3,6.7,9.1,11.5,13.9} \draw[nucol, thick] (\x,0.9) -- (\x,1.1);
  \node[above, nucol] at (6.7,1.1) {$q_j$};
  \node[above, nucol] at (9.1,1.1) {$q_{j+1}$};
  % the grid of the scalar, drawn at q_2 = epsilon_1 - q_3, so q_3 increases to the left
  \draw[<-, phicol] (-0.2,-1) node[left] {$q_3$} -- (14.4,-1);
  \foreach \x in {0.4,3.0,5.6,8.2,10.8,13.4} \draw[phicol, thick] (\x,-1.1) -- (\x,-0.9);
  \node[below, phicol] at (5.6,-1.1) {$q_{k+1}$};
  \node[below, phicol] at (8.2,-1.1) {$q_k$};
  % the gather and deposit of one node
  \draw[->, nucol, thick] (7.45,0.12) to[out=150, in=-60] (6.75,0.86);
  \draw[->, nucol, thick] (7.45,0.12) to[out=30, in=-120] (9.05,0.86);
  \draw[->, phicol, thick] (7.45,-0.12) to[out=-150, in=60] (5.65,-0.86);
  \draw[->, phicol, thick] (7.45,-0.12) to[out=-30, in=120] (8.15,-0.86);
  \node[nucol, left] at (6.62,0.62) {$\lambda$};
  \node[nucol, right] at (9.18,0.62) {$1-\lambda$};
  \node[phicol, left] at (5.52,-0.62) {$1-\lambda'$};
  \node[phicol, right] at (8.28,-0.62) {$\lambda'$};
\end{tikzpicture}
\caption{The transitions of the parent bin at $q_1$. The upper line is the grid of the neutrino, and the lower line
is the grid of the scalar, drawn at $q_2 = \epsilon_1-q_3$, such that the partner of each point is directly below it.
The band~\eqref{eq:band} (grey) is divided at the grid points of both daughters, and each sub-interval has one node at
its midpoint (circles). One node (filled) is shown with its two daughters: each is gathered from and deposited into
its two neighbouring grid points with the weights of equation~\eqref{eq:split}, $\lambda$ for the neutrino at $q_2^*$
and $\lambda'$ for the scalar at $q_3^*$.}
\label{fig:transitions}
\end{figure}
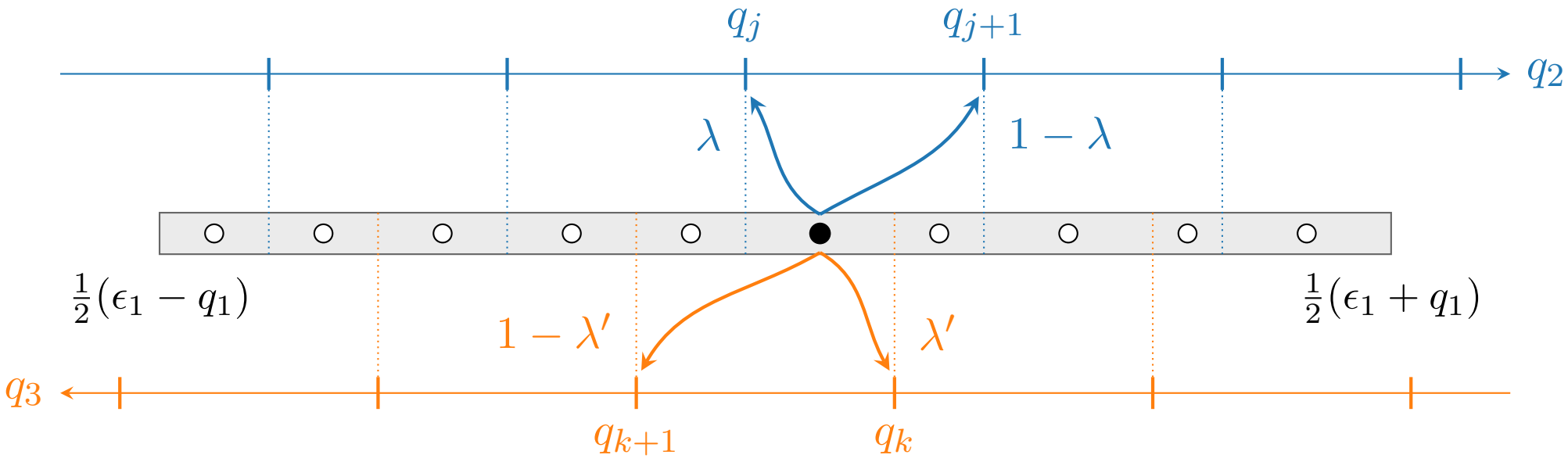

Each species is described by its occupations at the grid points of its own momentum grid, with trapezoid weights
$\Delta q$, such that the number of particles in the bin at $q_j$ is proportional to $g\,q_j^2\Delta q_j\bar f(q_j)$,
where $g$ is the number of internal degrees of freedom. Consider the parent bin at $q_1$, with energy $\epsilon_1$. We
divide the band~\eqref{eq:band} at the grid points $q_j$ of the neutrino and at the points $\epsilon_1-q_k$ whose
partners are grid points $q_k$ of the scalar, and place one node $q_2^*$ at the midpoint of each sub-interval, with the
width of the sub-interval as its weight $w$ (figure~\ref{fig:transitions}). The partner of a node is at $q_3^* =
\epsilon_1-q_2^*$. Inside a sub-interval both daughters are interpolated between the same two grid points, so the
integrand is smooth there, and since the nodes move smoothly with $a$, the right-hand side has no discontinuity when an
edge of the band crosses a grid point.

Each node is one transition, which changes the number of particles at the rate
\begin{equation}
  R = K\,\Delta q_1\,\frac{q_1}{\epsilon_1}\,w\,\Lambda(q_1,q_2^*,q_3^*) ,
  \label{eq:noderate}
\end{equation}
where $\Lambda$ is evaluated with the occupation of the parent at its grid point and those of the daughters gathered at
$q_2^*$ and $q_3^*$. The rate is scattered into the three species as
\begin{equation}
  \frac{\partial\bar f_{\nuH}(q_1)}{\partial\tau} = \frac{1}{q_1^2\Delta q_1}\sum_{q_2^*} R ,
  \quad
  \frac{\partial\bar f_{\nul}(q_j)}{\partial\tau} = -\frac{1}{q_j^2\Delta q_j}\sum_{q_1,\,q_2^*}\lambda_j R ,
  \quad
  \frac{\partial\bar f_{\varphi}(q_k)}{\partial\tau} = -\frac{2}{q_k^2\Delta q_k}\sum_{q_1,\,q_2^*}\lambda_k R ,
  \label{eq:scatter}
\end{equation}
where the first equation is the quadrature of equation~\eqref{eq:bg} for the parent, and $\lambda_j$ is the weight
that the grid point $q_j$ receives when the neutrino is deposited at $q_2^*$, and $\lambda_k$ likewise for the scalar
at $q_3^*$. A deposit at $q^*$ between the grid points $q_j$ and $q_{j+1}$ is split between them with the weights
\begin{equation}
  \lambda = \frac{q_{j+1}-q^*}{q_{j+1}-q_j}
  \quad\text{and}\quad 1-\lambda ,
  \qquad\text{such that}\qquad
  \lambda q_j + (1-\lambda)\,q_{j+1} = q^* ,
  \label{eq:split}
\end{equation}
and all other grid points receive nothing. Since the two weights sum to one, a transition gives each daughter as many
particles as the parent loses. Since their first moment is $q^*$ and $q_2^*+q_3^* = \epsilon_1$, it also gives the two
daughters the energy that the parent loses. Thus, number and energy are conserved to machine precision at any
resolution.

The occupations of the daughters at the nodes are gathered with the same weights. However, we do not interpolate
the occupation itself but the logarithm of
\begin{equation}
  \eta \equiv \frac{1\mp\bar f}{\bar f} ,
  \qquad
  \ln\eta_{\nul}(q_2^*) = \lambda\ln\eta_{\nul}(q_j) + (1-\lambda)\ln\eta_{\nul}(q_{j+1}) ,
  \label{eq:gather}
\end{equation}
with the upper sign for the neutrinos and the lower one for the scalar, and likewise for the scalar at $q_3^*$. In
terms of $\eta$ the combination~\eqref{eq:Lambda} factorises as
\begin{equation}
  \Lambda = \bar f_{\nuH}\bar f_{\nul}\bar f_\varphi\,\bigl(\eta_{\nuH} - \eta_{\nul}\,\eta_\varphi\bigr) ,
  \label{eq:Lambdaeta}
\end{equation}
so it vanishes when $\ln\eta_{\nuH} = \ln\eta_{\nul} + \ln\eta_\varphi$. At equilibrium each species has a
Fermi--Dirac or Bose--Einstein distribution, for which $\ln\eta = (\epsilon-\mu)/T$. For the massless daughters this
is linear in $q$, so the gather~\eqref{eq:gather} reproduces it exactly at the nodes. With $q_2^*+q_3^* = \epsilon_1$ and $\mu_{\nuH} = \mu_{\nul}+\mu_\varphi$ the two gathered
logarithms then add up to $\ln\eta_{\nuH}(q_1)$ at each node. $\Lambda$ thus vanishes node by node, and the
discrete collision term is exactly zero at detailed balance for any grid.

The gathered $\eta$ is the weighted geometric mean $\eta(q_j)^{\lambda}\,\eta(q_{j+1})^{1-\lambda}$, so the gathered
occupation vanishes when either of the two bins is empty. The daughters change at the rate $-\Lambda$, which is
linear in the occupation of each of them,
\begin{equation}
  -\Lambda = \bar f_{\nuH}(1+\bar f_\varphi) - (\bar f_{\nuH}+\bar f_\varphi)\,\bar f_{\nul}
           = \bar f_{\nuH}(1-\bar f_{\nul}) - (\bar f_{\nul}-\bar f_{\nuH})\,\bar f_\varphi ,
  \label{eq:gainloss}
\end{equation}
where in both forms the first term is a gain, and the only term that can remove particles from a daughter is
proportional to its own gathered occupation. An empty bin is then never charged for particles that its neighbour
holds, and the derivative of its occupation is never negative. With this gather the background does not
need a finer daughter grid as $\Gamma$ grows: with Planck data, the parameters inferred with the proxy of
section~\ref{sec:data} move by about 0.01 standard deviations when its daughter grid is refined from 64 to 384 bins
at $\Gamma = 10^{11}$--$10^{14}\,\kms$.

The linearisation of $\Lambda$ at a node gives the coefficients of the three
perturbations, $c_{\nuH} = -1+\bar f_{\nul}-\bar f_\varphi$, $c_{\nul} = \bar f_\varphi+\bar f_{\nuH}$ and
$c_\varphi = \bar f_{\nul}-\bar f_{\nuH}$, and each perturbation enters the multipole $\ell$ of each species through
the Legendre polynomial of the angle between the two momenta, evaluated by recurrence at the exact kinematics of the
node.
Since the three species are scattered from the same node with the same weights, the discrete operator conserves
number and energy at $\ell=0$ and momentum at $\ell=1$ to machine precision. The multipole dependence of the two terms of the proxy rate is obtained in the same expansion:
$\beta_\ell = \ell(\ell+1)/2-2$ for the leading term, and for the next-to-leading term the coefficient $\alpha_\ell =
(3\ell^4+2\ell^3-11\ell^2+6\ell)/32$ of ref.~\cite{Chen:2022idm}. The latter is only valid for $q_1/(am_{\nuH})\gtrsim
\ell^2$, and we instead tabulate its average over the momentum distribution of the parent, $\alpha_\ell(X)$, which grows
roughly as $\ell^3$.

The scalar starts empty, and the parent becomes extinct at late times.
Using $F_i = \delta f_i$ as variable means that an empty bin has no perturbation and no division by zero. The parent's
occupation falls by hundreds of orders of magnitude, so the integrator carries it in rescaled units, and its logarithm,
which the perturbations need, is computed with a floor of $10^{-100}$. The largest momentum a daughter can be emitted
with is $\tfrac12[(q_{1,\max}^2+a^2m_{\nuH}^2)^{1/2}+q_{1,\max}]$, which grows with $a$ and stops at $a=1$, so the
daughter grids are sized to contain it and no energy is lost at the upper edge.

\section{The exponential integrator}
\label{app:etd}

The stiffness of the background equations sits in the diagonal of their Jacobian, the loss rate of each momentum bin.
The parent's diagonal tends to $-a\Gamma$, which is the dominant eigenvalue of the system: late in the decay the
off-diagonal part of the Jacobian is five to nine orders of magnitude smaller. This means that an explicit integrator is
limited by the decay rate long after the parent has disappeared, and an implicit one must factorise a matrix with
about a thousand rows at each step.

For this reason we split the right-hand side $f(y)$ of the system $y' = f(y)$ into its diagonal and the rest,
\begin{equation}
  y' = Ly + N(y), \qquad L = \mathrm{diag}\,J(y_n), \qquad N(y) \equiv f(y) - Ly ,
  \label{eq:etdsplit}
\end{equation}
where $J$ is the Jacobian, $L$ is frozen over a step from $y_n$ to $y_{n+1}$ of length $h$, and $N$ is evaluated
afresh at each stage. The linear part is then integrated exactly, and only $N$ is approximated. We use the
fourth-order exponential time differencing scheme of Cox and Matthews~\cite{CoxMatthews:2002,Hochbruck:2010}. With
$z = hL$ and the functions
\begin{equation}
  \varphi_1(z) = \frac{e^{z}-1}{z}, \qquad
  \varphi_2(z) = \frac{e^{z}-1-z}{z^{2}}, \qquad
  \varphi_3(z) = \frac{e^{z}-1-z-z^{2}/2}{z^{3}},
  \label{eq:phifuncs}
\end{equation}
a step consists of three stages,
\begin{align}
  a &= e^{z/2}\,y_n + \tfrac{h}{2}\,\varphi_1(z/2)\,N(y_n), \nonumber\\
  b &= e^{z/2}\,y_n + \tfrac{h}{2}\,\varphi_1(z/2)\,N(a), \label{eq:etdstages}\\
  c &= e^{z/2}\,a + \tfrac{h}{2}\,\varphi_1(z/2)\,\bigl[2N(b) - N(y_n)\bigr], \nonumber
\end{align}
followed by the update
\begin{equation}
  y_{n+1} = e^{z}\,y_n + h\Bigl\{\bigl[\varphi_1 - 3\varphi_2 + 4\varphi_3\bigr]N(y_n)
  + 2\bigl[\varphi_2 - 2\varphi_3\bigr]\bigl[N(a) + N(b)\bigr] + \bigl[4\varphi_3 - \varphi_2\bigr]N(c)\Bigr\},
  \label{eq:etdupdate}
\end{equation}
where the functions are evaluated at $z$. Since $L$ is diagonal, all of these are evaluated component by component,
and for $|z|<0.5$ we use their Taylor series to avoid cancellations. For $L\to0$ we have $\varphi_1\to1$,
$\varphi_2\to1/2$ and $\varphi_3\to1/6$, and the stages become $a = y_n + \tfrac{h}{2}N(y_n)$,
$b = y_n + \tfrac{h}{2}N(a)$ and $c = y_n + hN(b)$, while the update becomes
\begin{equation}
  y_{n+1} = y_n + \frac{h}{6}\bigl[N(y_n) + 2N(a) + 2N(b) + N(c)\bigr] ,
\end{equation}
which is the classical fourth-order Runge--Kutta method. Each stage is exact for $y' = dy + g$ with constant $g$, which
describes the collision term late in the decay: a fast relaxation towards a slowly moving equilibrium. The step size is controlled with an embedded third-order solution, obtained by replacing $N(c)$ in the last term of
equation~\eqref{eq:etdupdate} by $N(y_{n+1})$. The difference between the two is $h\,[4\varphi_3 -
\varphi_2]\,[N(y_{n+1}) - N(c)]$, and since $N(y_{n+1})$ is the first evaluation of the next step, the estimate costs
nothing extra. It vanishes for constant $N$, so the stiff relaxation does not limit the step.

The fixed point of the scheme is exact for any $L$: at $f(y^*) = 0$ we have $N(y^*) =
-Ly^*$, and since $z\varphi_1(z) = e^z - 1$ the update returns $y^*$. A wrong diagonal thus costs efficiency but not
accuracy, and a species with no diagonal is integrated with the classical Runge--Kutta method. Furthermore, the sampled
solution is what \CLASS{} uses to build the source functions, so the solution between the steps must be accurate as
well. We interpolate $N$ quadratically through its stage values and integrate the variation-of-constants formula
exactly, which costs no extra evaluations and is more accurate than cubic Hermite interpolation by two orders of
magnitude on a stiff test problem. Finally, the order matters: a second-order version of the same scheme was slower than
the explicit integrator. On the perturbations the exponential integrator is 1.2 to 4.9 times faster than the explicit
Dormand--Prince method for $\Gamma = 10^5$ to $10^9\,\kms$, with the gain growing with $\Gamma$, and on the background
it is 22 times faster at $\Gamma = 10^8\,\kms$.

\bibliographystyle{utcaps}
\bibliography{refs}

\end{document}